# Surface-Potential-Based Modeling of MOS Capacitors Including Non-Ideal Effects for SiC CMOS Processes

Md Majharul Islam
*Department of Electrical Engineering and Computer Science (EECS)*
*University of Arkansas*
Fayetteville, AR, USA,72701
mi031@uark.edu ORCID( 0009-0001-1755-1891)

Aireen Amir Jalal
Department of Electrical Engineering and Computer Science (EECS)
University of Arkansas
Fayetteville, AR, USA,72701
ajalal@uark.edu

Priyam Saha
*Department of Electrical Engineering and Computer Science (EECS)*
*University of Arkansas*
Fayetteville, AR, USA,72701
psaha1@uark.edu

Kevin Chen
*Department of Electrical Engineering and Computer Science (EECS)*
*University of Arkansas*
Fayetteville, AR, USA,72701
kc053@uark.edu

Zakia Sultana
*Department of Electrical Engineering and Computer Science (EECS)*
University of Arkansas
Fayetteville, AR, USA,72701
zsultana@uark.edu

Abu Shahir Md Khalid Hasan
*Department of Electrical Engineering and Computer Science (EECS)*
*University of Arkansas*
Fayetteville, AR, USA,72701
ah162@uark.edu

Peter Reid Wilson
*Department of Electrical Engineering and Computer Science (EECS)*
*University of Arkansas*
Fayetteville, AR, USA,72701
pwilson4@uark.edu

Homer A. Mantooth
*Department of Electrical Engineering and Computer Science (EECS)*
*University of Arkansas*
Fayetteville, AR, USA,72701
mantooth@uark.edu

***Abstract—* The metal-oxide-semiconductor capacitor (MOSCAP) is one of the most extensively studied and well-understood devices in semiconductor physics, especially for silicon (Si). However, practical MOSCAPs, especially non-silicon ones often exhibit non-ideal behaviors due to fabrication processes, oxide interfaces, material properties, measurement-related anomalies, interface trapping, and material defects etc are still not explored thoroughly. Efforts have been made to model MOSCAP for both Silicon and SiC based devices which generally ignore non-ideal scenarios. In this study, A surface potential based analytical model has been developed to accommodate different non-ideal effects. This study illustrates how interface trap density, fixed oxide charge, terminal impedance, and minority carrier generation lifetime influence capacitance-voltage (C-V) characteristics and overall device behavior. An interactive visualization tool has been developed to simulate the model. The visualization tool provides valuable insights into the impact of these non-ideal effects and can aid in the analysis, design, and optimization of SiC-based MOS devices.**

## I. Introduction

Silicon carbide (SiC) devices have demonstrated significant advantages for power electronics and high-temperature applications. In parallel, research and process development have made substantial progress toward extending SiC technology to low-voltage analog and digital integrated circuits using CMOS-compatible processes [1], [2]. Dedicated SiC fabrication facilities have further accelerated this development and enabled increasingly complex integrated electronics for high-temperature and harsh-environment operation [3]. Despite this progress, SiC CMOS remains less mature than its silicon counterpart for low-voltage applications. One of the major remaining challenges is the non-ideal behavior of the $SiO_2$/SiC interface, where interface states and related charge effects can strongly influence device electrostatics, capacitance, threshold voltage, and overall circuit [4], [5], [6]. Due to that SiC/SiO2

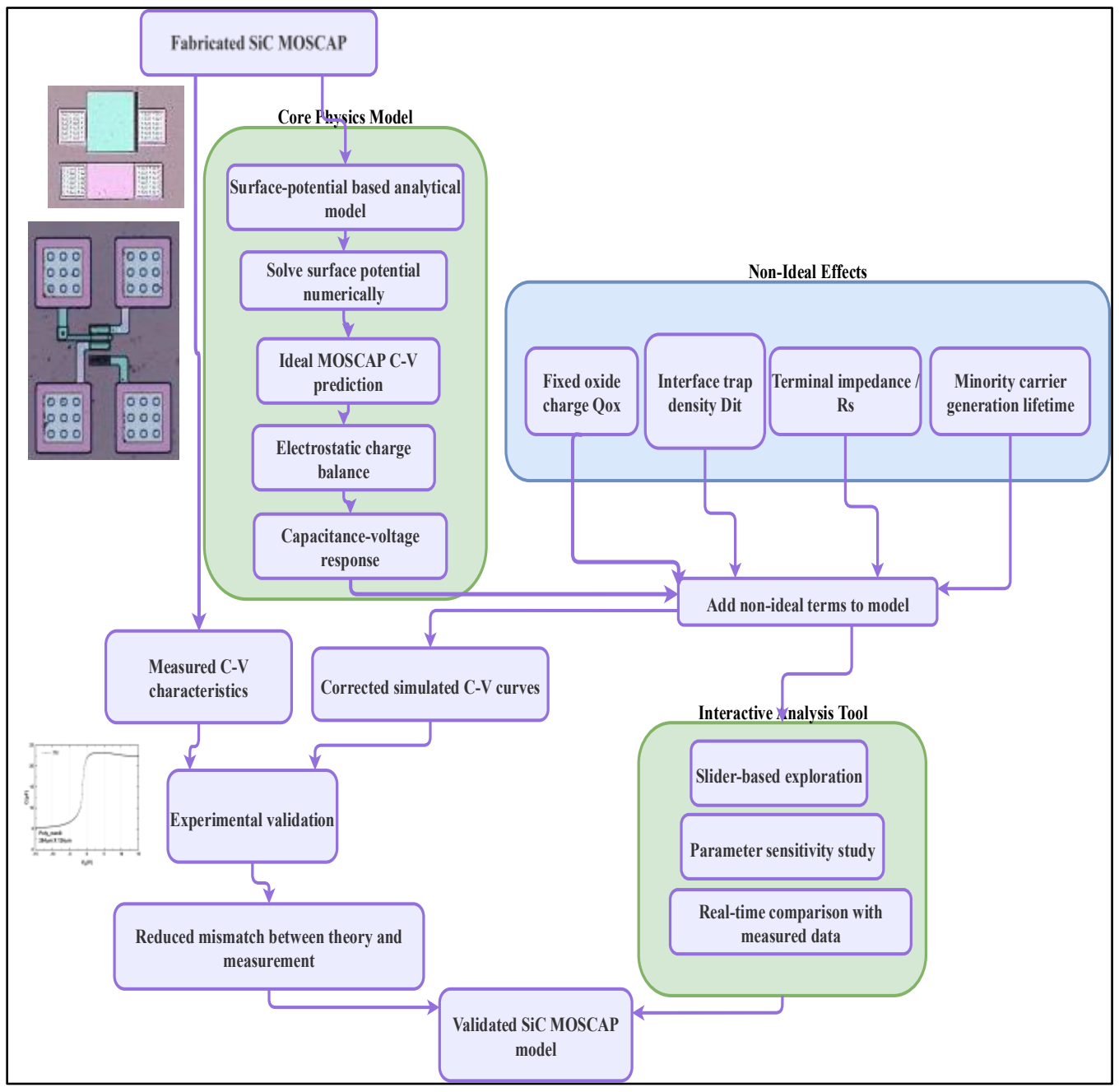

*Figure 1: Overview of the Framework for the Model development, visualization and Validation Process*

This work is funded in part the U.S. National Science Foundation under Award No. 2131972, the U.S. Department of Defense through the Army Research Office under Award No. W911NF2520094, and through the Army Research Laboratory under Award No. W911NF262A096.

interface, challenges like trap charge, threshold voltage instability and overall reliability of SiC based CMOS device remain open research challenges. [2], [7]

Accurate representation of the gate oxide and $SiO_2$/4H-SiC interface is therefore important for both process characterization and compact-model development. MOS capacitors are particularly useful test structures because they isolate the gate stack from MOSFET channel transport and source/drain effects and provide direct information on oxide capacitance, flatband voltage, semiconductor depletion, and interface-state response.

Compared with the mature Si/$SiO_2$ system, measured SiC MOS-capacitor characteristics exhibit stronger non-ideal behavior. Interface states modify the surface electrostatics and contribute to frequency-dependent capacitance and conductance. Fixed or trapped oxide charge shifts the C–V characteristic, while the low minority-carrier concentration of wide-bandgap SiC can suppress the equilibrium inversion response during practical measurements. In addition, series resistance associated with the semiconductor, contacts, and measurement path can distort the measured capacitance at higher frequencies. These mechanisms can produce overlapping changes in a measured C–V curve and therefore should not be represented by a single empirical correction.

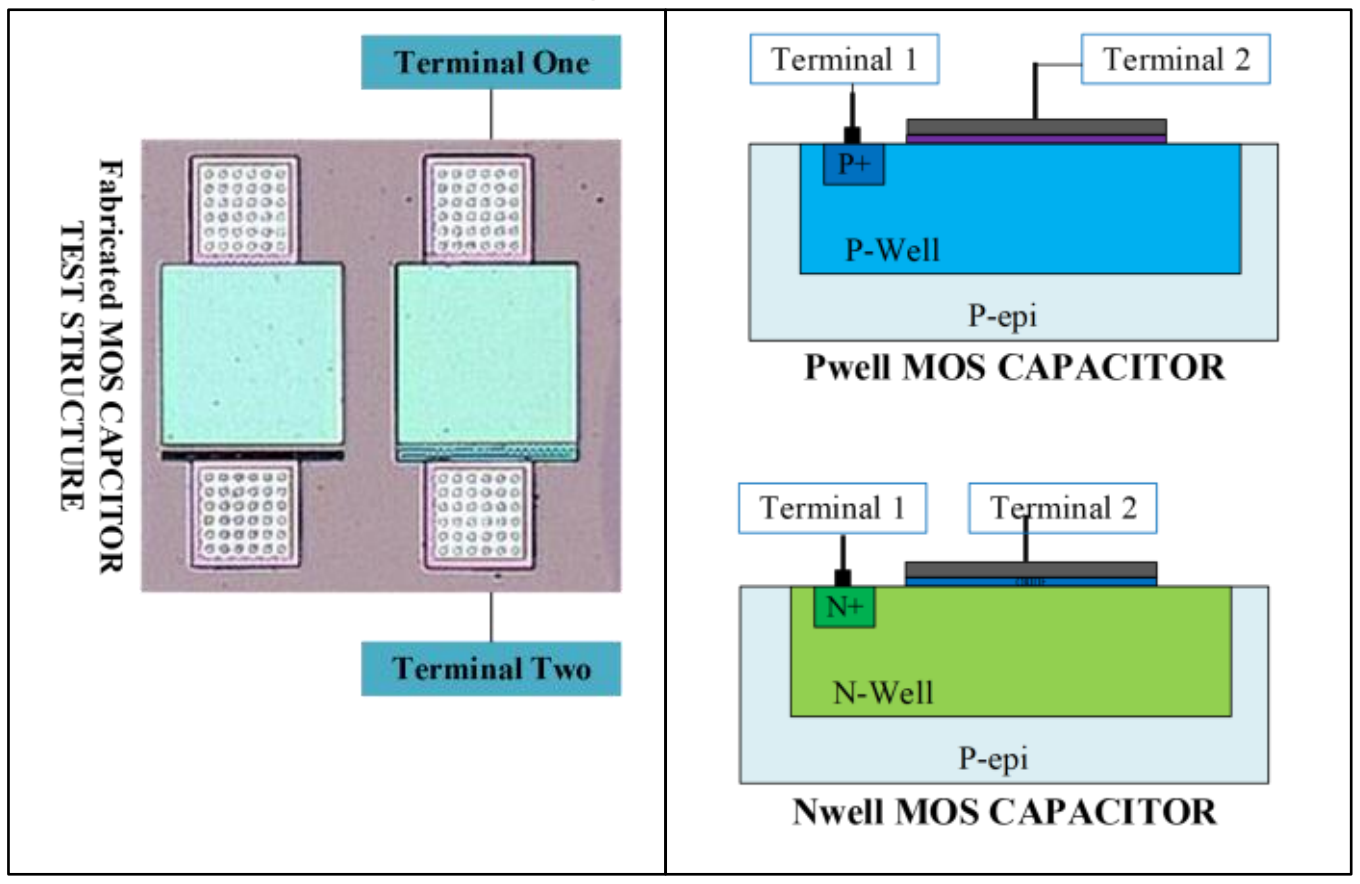

*Figure 2: Macrograph of the fabricated MOS Capacitor structuire with 100x100uM Pad for Probing (left) and The Schematic Structure of The MOS CAP Layout (Right)*

Surface-potential formulations provide a convenient physical basis for treating these effects because semiconductor charge is calculated directly from the electrostatic state of the MOS structure. Surface-potential modeling and interface-trap formulations, this work focuses on using a common MOSCAP formulation to examine several experimentally relevant non-ideal effects and their characteristic influence on measured C–V behavior.

The main contributions of this work are: 1) a surface-potential-based SiC MOSCAP formulation; 2) compact inclusion of fixed oxide charge, interface-trap response, minority-carrier limitation, and terminal series resistance; 3) validation against measured room-temperature C–V characteristics over multiple frequencies; and 4) an interactive visualization tool that allows individual model parameters and non-ideal mechanisms to be varied and compared directly.

### *A. Relationship to prior SiC compact-model work*

Prior compact modeling work established a progression from surface-potential modeling of low-voltage 4H-SiC MOSFETs [7], [8], to geometry-scalable BSIM4SiC compact models [8]and temperature-dependent DC and C–V modeling [7]. Related efforts have also extended physics-based capacitor modeling to AlScN ferroelectric devices and SiC-compatible memory structures [9], [10]. Most of these studies emphasize transistor- or circuit-level behavior. The present work complements them by focusing directly on the $SiO_2$/4H-SiC MOS capacitor as a process-level test structure and using a surface-potential formulation to distinguish gate-stack electrostatics, interface-state response, minority-carrier limitations, and terminal measurement effects. The resulting electrical parameters provide physically informed inputs for subsequent SiC MOSFET compact-model calibration and PDK development.

## II. DEVICE FABRICATION AND MEASUREMENT

### *A. Fabrication of MOSCAP Devices*

The MOS capacitors were fabricated as test structures within the 4H-SiC CMOS process euro practice/Fraunhofer IISB [11]. The structures were formed on 4H-SiC substrate and P type epilayer with n/p type well. Implanted regions were activated at $(1700^{\circ}\text{C})$ for 30 min in ***Ar*** using a carbon cap. A nominal $(\mathbf{55\ nm})$gate oxide was formed at $(\mathbf{1300^{\circ}C})$,followed by a $(1300^{\circ}\text{C})$,60-min NO post-oxidation anneal. The gate electrode was in-situ n-type polysilicon with a reported sheet resistance of approximately $(13\ \Omega/\square)$.

For electrical contacts, the n-type contact used NiAl containing 2.6 wt.% Al, while the p-type contact used Ti/Al with nominal thicknesses of 80/300 nm. Contact annealing was performed at $(1050^{\circ}\text{C})$for 5 min. with SiO2/Si3N4 for final passivation.

The MOSCAP analysis in this work has a 55-nm gate oxide, $NO$ post-oxidation anneals, and n-doped-polysilicon gate, directly affect $(\boldsymbol{C_{ox}})$, $(\boldsymbol{V_{FB}})$,interface-state response, and the measured C–V characteristic.[12]

### *B. Characterization*

Capacitance–voltage measurements were performed using a Keysight B1500A probe station with curve tracer parameter or impedance analyzer connected to the MOS capacitor through a probe station. A small-signal ac excitation of 50mV was applied while the gate bias was swept from - 15 V to +15 V. Measurements were obtained for the frequency of 100k Hz and 1M Hz at room temperature.

The measured C–V characteristics are used to evaluate the surface-potential model over accumulation, depletion, and the inversion/deep-depletion side of the characteristic. Measurements at multiple frequencies provide additional sensitivity to interface-state response and terminal impedance. Where conductance data are available, the corresponding G–V characteristics are used as an additional constraint on the frequency-dependent interface response.

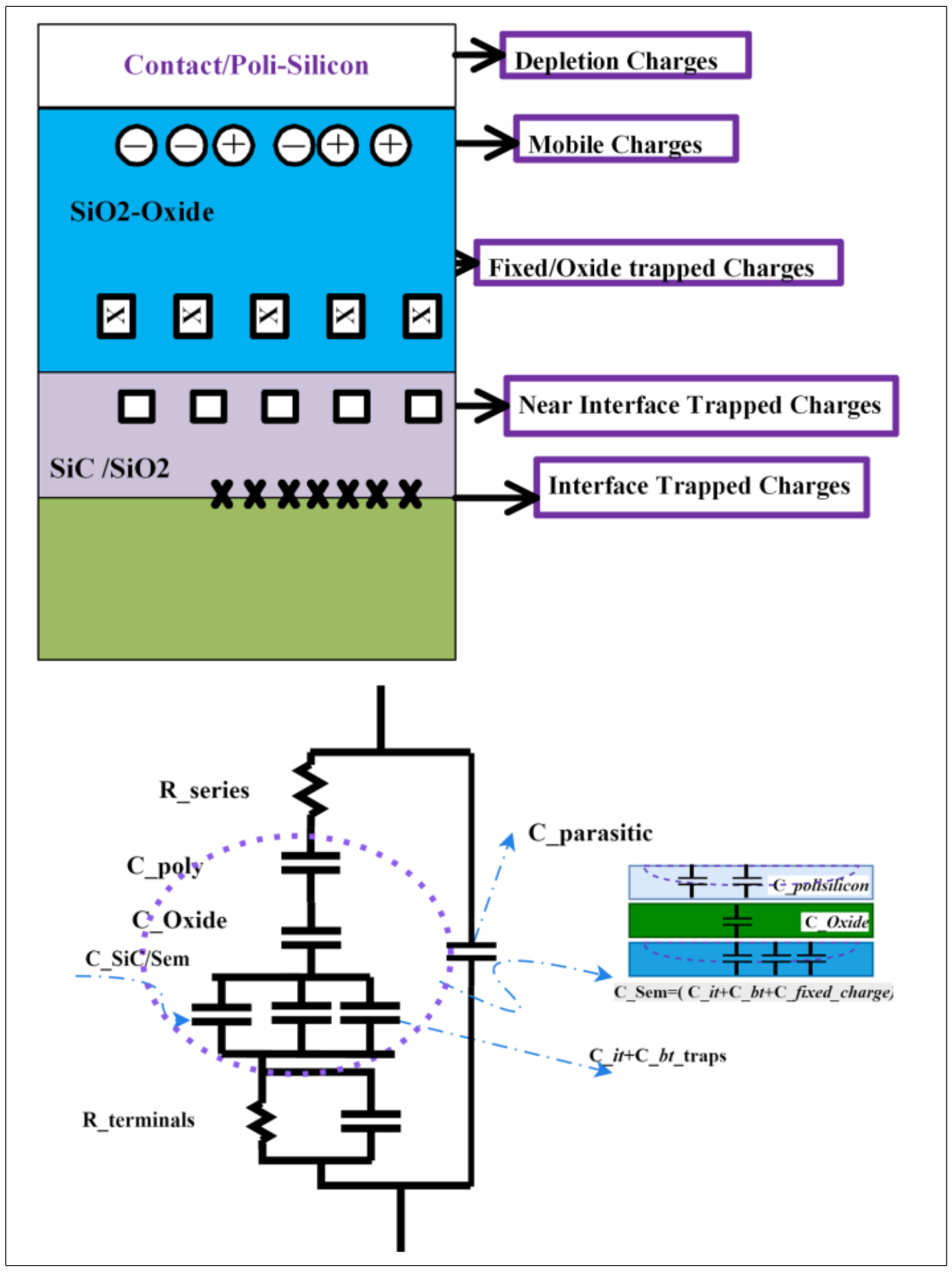

*Figure 3: Different Charge trapping illustration as one of the sources of non-ideal behavior from SiC/SiO2 Interface(top) Equivalent non ideal MOS Capacitor considering lumped Charge and parasitic impedance*

The measured characteristics are compared first with the ideal surface-potential solution and subsequently with the model after introducing the non-ideal terms described in Section III, IV. This sequence allows the contributions of oxide charge, interface traps, minority-carrier response, and terminal impedance to be examined separately rather than absorbed into a single unconstrained fit.

## III. SURFACE-POTENTIAL-BASED MOSCAP MODEL

The proposed model uses the semiconductor surface potential, $(\boldsymbol{\psi_s})$, as the central variable for describing the MOS capacitor electrostatics. For each applied gate voltage, the oxide capacitance and flatband voltage are first determined from the oxide thickness, permittivity, work-function difference, and effective oxide charge. The semiconductor charge is then calculated from a Poisson-Boltzmann formulation, which relates carrier redistribution near the SiO2/Semiconductor interface to the surface potential.

Because the semiconductor charge depends nonlinearly on $(\boldsymbol{\psi_s})$, the gate-voltage relation cannot be solved directly. The model therefore formulates the MOS electrostatic relation as an implicit equation and solves for $(\boldsymbol{\psi_s})$ using a damped Newton iteration. The solution from the previous gate-bias point is used as the initial condition for the next point, which improves numerical stability across accumulation, depletion, and inversion or deep-depletion [13], [14], [15].

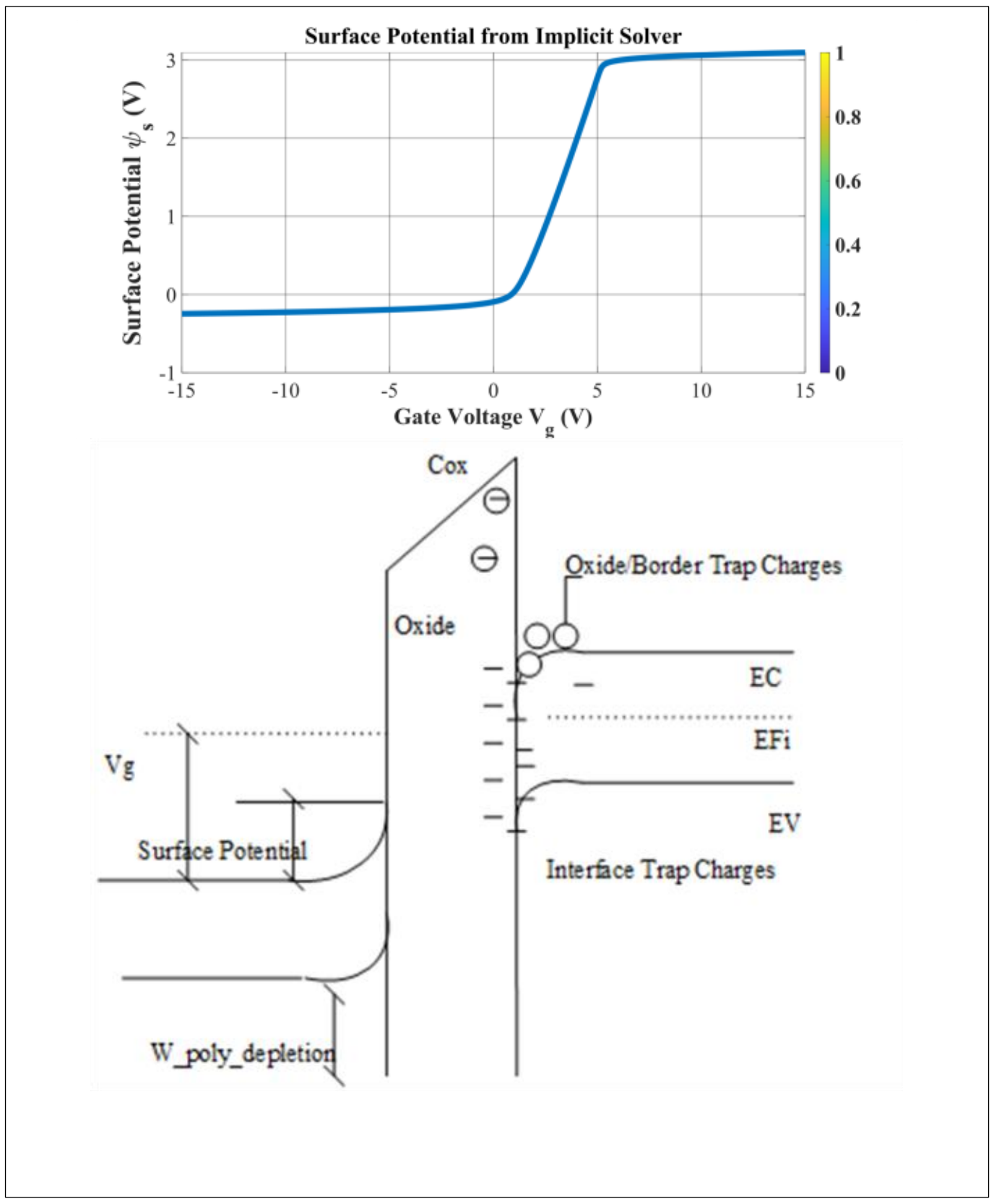

*Figure 4: Semiconductor Surface Potential as Function of Applied Bias at gate (Terminal 1) (top) and Energy Band Diagram depicting non ideal charge trapping illustration effecting surface potential for n+-dopped polysilicon gate*

Once the surface potential has been obtained, the semiconductor differential capacitance is calculated from the derivative of the semiconductor charge with respect to $(\boldsymbol{\psi_s})$. Low- and high-frequency capacitance limits are obtained from the same electrostatic solution. In the low-frequency limit, both majority and minority carriers contribute to the incremental charge response, whereas in the high-frequency limit the minority-carrier contribution is suppressed. An effective generation-response time is used to interpolate between these limits and to reproduce the limited minority-carrier response expected in 4H-SiC.

### *A. Non-ideal effects*

Non-Ideal effects are introduced after the basic semiconductor response has been established. Interface-trap and optional border-trap capacitances are represented using frequency-dependent compact terms, while poly depletion can be included through an effective oxide capacitance. These terms are combined with the semiconductor capacitance to obtain the intrinsic MOS [2], [14], [16].

$C_{SEM} = C_S + C_{it} + C_{bt}$ Where, $C_{sem}$ is semiconductor surface capacitance and Cit is due to interface trapes and Cbt is border trap capacitance. The Intrinsic Mos capacitance due to surface and oxide becomes $C_{MOS} = (C_{ox,eff} \ X \ C_{sem})/(C_{ox,eff}+C_{sem})$.

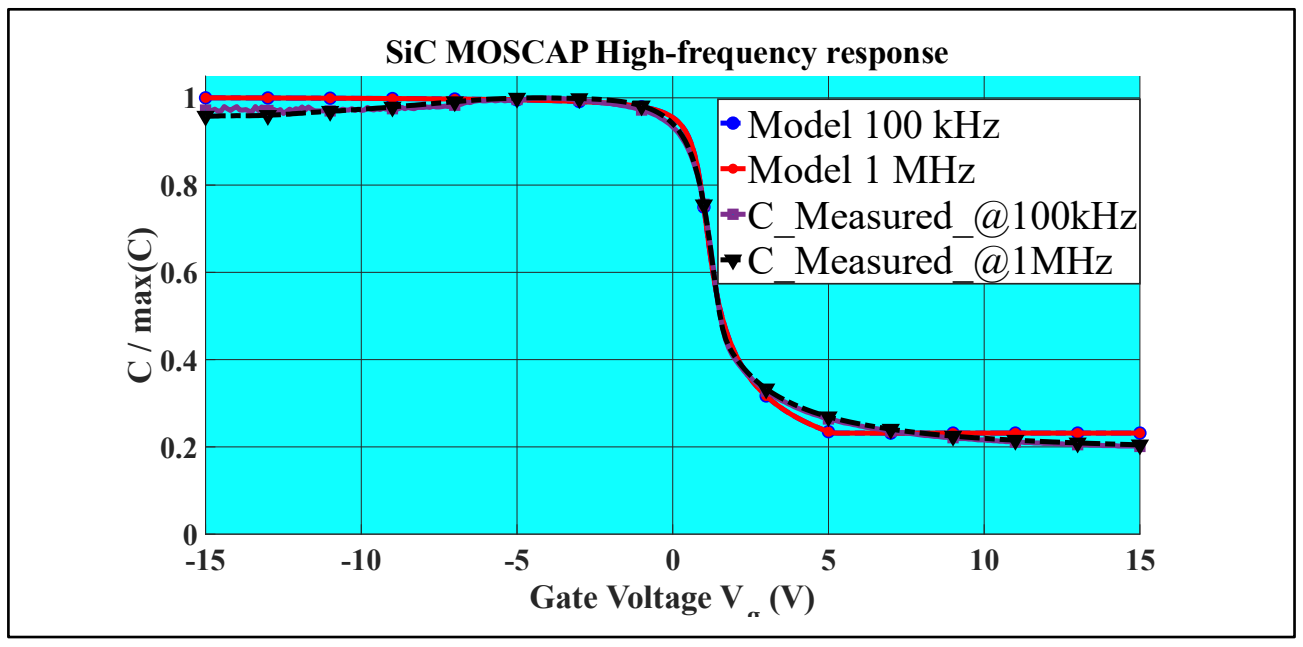

*Figure 5: Measured vs Modeled normalized Capacitor Behavior at 1MHz and 100kHz showing less 2% error*

Finally, the intrinsic capacitance is converted to the terminal device capacitance using the capacitor area and optional parasitic capacitance. Series resistance is then included as a measurement-related correction that reduces the apparent capacitance at higher frequency. The resulting $(C_{meas}(V_G, \omega))$ is the final model output and is directly compared with measured C–V characteristics. This sequence preserves the distinction between the basic MOS electrostatics and the additional physical or measurement-related non-idealities included in the interactive MATLAB model.

### *B. Ideal electrostatics*

Initially the Oxide capacitance was calculated from Eqn 1 and final surface potential equation as variable established as equation (2) and charge has been calculated from equation 4, that solve the numerical solution using damped newton method for each gate bias voltage to find the surface charge and the corresponding capacitance. The fixed charge, interface trap change, border trapped charge that has been illustrated in figure 3 and 4. A more elaborate description can be found in the GitHub [17].

| | | |
| --- | --- | --- |
| Oxide- gate dielectric capacitance calculation | $c_{ox} = \varepsilon_{ox}/t_{ox}$ <br> **Thermal Potential,** $V_T = \frac{kT}{q}$ <br> **Normalized Potential,** $\eta = \frac{\psi_S}{V_T}$ | (1) |
| Flat band voltage calculation, Poisson Boltzmann formulation for integration of the surface potential $(\psi_s)$ | $V_{FB} = \phi_{ms} - \frac{Q_{ox}}{c_{ox}}$ <br> $r^2 = \left\{\frac{\eta_i}{N_A}\right\}^2$ <br> $F = e^{-\eta} + \eta - 1 + r^2(e\eta - \eta - 1)$ <br> $\eta$ is normalized Potential (1c) | *(2)* |
| Surface charge function of F (eqn 2(c) | $Q_s = -\text{sgn}(\psi_s)\sqrt{2\varepsilon_s q N_A V_T F}$ | **(3)** |
| Surface potential | $V_G = V_{FB} + \psi_s - \frac{Q_s}{c_{ox}}$ | **(4)** |
| Normalizing Equation for residue calculation (Damped newton) | $R = V_{FB} + \psi_S \ \frac{Q_S}{C_{OX}} - V_G$ <br> $R' = 1 - \left(\frac{1}{Cox}\right)\left(\frac{dQs}{d\psi_S}\right)$ | **(5)** |
| Newton iterative solution | $\psi_s^{k+1} = \psi_s^k - \frac{\lambda R}{R'}$ | **(6)** |
| Semiconductor surface response | $c_s = -\frac{dQ_s}{d\psi_s}$ | **(7)** |
| Frequency response- minority-carrier effect | $c_s = c_{s,HF} + \frac{(c_{s,LF} - c_{s,HF})}{\left[1 + (\omega\tau_{gen})^2\right]}$ | **(8)** |
| Interface traps response | $c_{it} = \frac{c_{it,0}}{[1 + (\omega\tau_{it})^2]}$ | **(9)** |
| Intrinsic c–v -mos c | $c_{MOS} = \frac{c_{ox,eff}c_{sem}}{(c_{ox,eff} + c_{sem})}$ | **(10)** |
| Series-resistance effect | $C_{meas} = \frac{C_0}{[1 + (\omega R_s C_0)^2]}$ | **(11)** |

## IV. SIMULATION TOOL IMPLEMENTATION

A MATLAB based package has been developed and v1.2 has been released in GitHub repo [17]

### *A. Interactive Visualization*

Interactive MOS electrostatic solver is a useful tool for investigating effects. Earlier similar tools were developed for Si based physics in ideal [13]. This work addresses SiC physics including non-ideal scenarios. The surface-potential model is implemented in MATLAB as both a numerical solver and an interactive visualization environment. The same underlying equations are used in both modes so that parameter sweeps performed in the graphical interface remain consistent with the calculated C–V characteristics used for model validation.

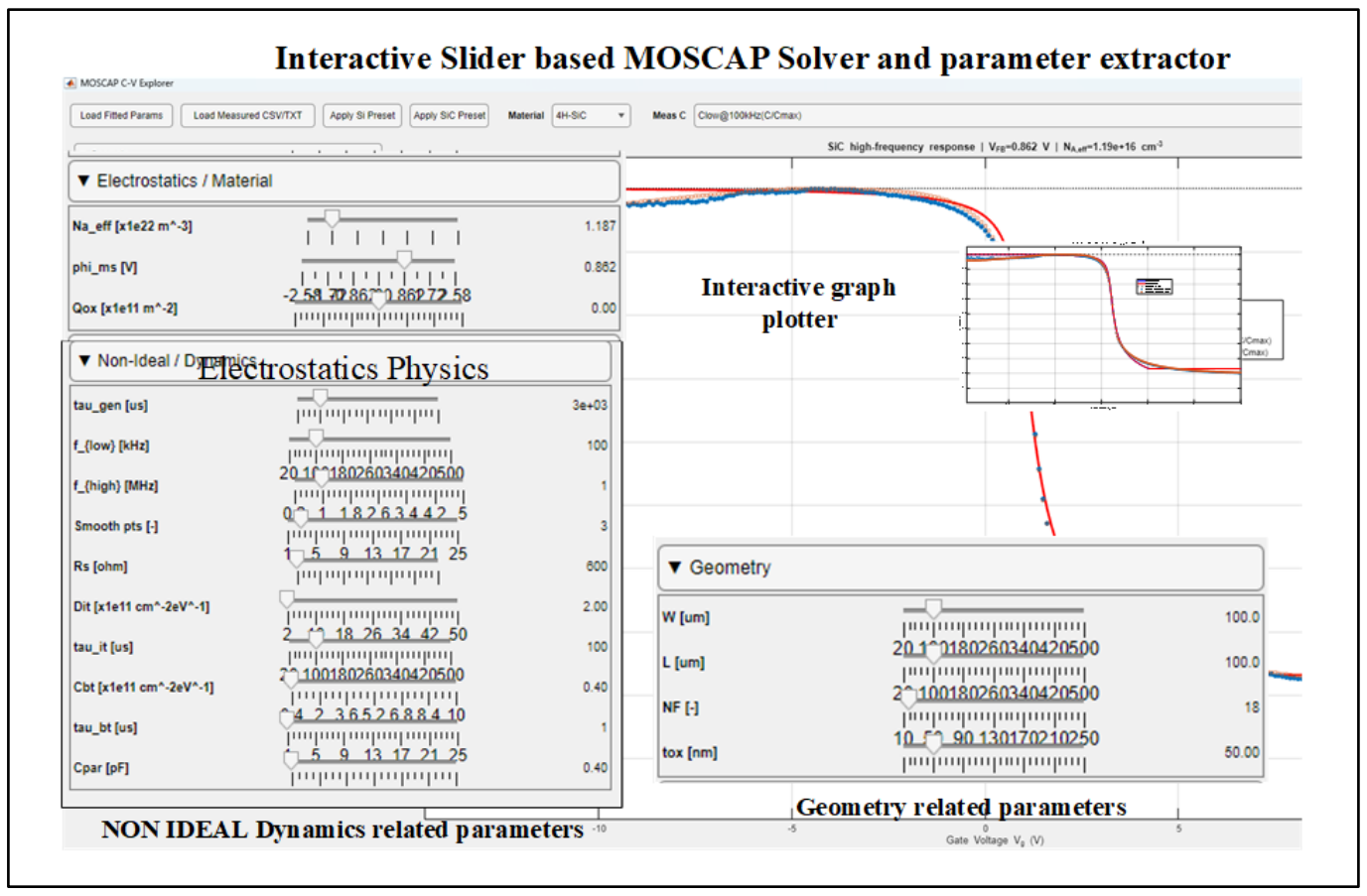

*Figure 6: A Screenshot showing a MATLAB-based interactive visualizer for examining the effects of non-ideal SiC MOS parameters on ideal electrostatic behavior.*

The interface allows the user to select the semiconductor material and vary the principal electrical and geometrical parameters, including oxide thickness, effective doping, flatband voltage, interface-trap contribution, minority-carrier response time, parasitic capacitance, and series resistance. Each parameter changes updates the calculated C–V characteristic in real time. This provides a direct way to distinguish the characteristic signatures of different non-ideal mechanisms rather than treating all deviations from an ideal MOS response as a single fitting error.

For example, changes in effective oxide charge primarily shift the C–V characteristic along the voltage axis, while interface-trap parameters modify the transition region and its frequency dependence. The minority-carrier response controls the degree to which the capacitance approaches equilibrium inversion or remains in deep depletion, whereas series resistance mainly suppresses the apparent capacitance at higher measurement frequencies. These effects can be enabled or varied independently in the visualization environment.

The MATLAB tool also supports measured data import and overlay. Experimental and simulated characteristics can therefore be displayed on the same axes while the model parameters are adjusted. The purpose of this implementation is not to uniquely identify microscopic defect properties from C–V data alone, but to provide a physically organized environment for sensitivity analysis, model calibration, and interpretation of measured SiC MOSCAP behavior.

## *B. Automated Physics-Based Parameter Optimization*

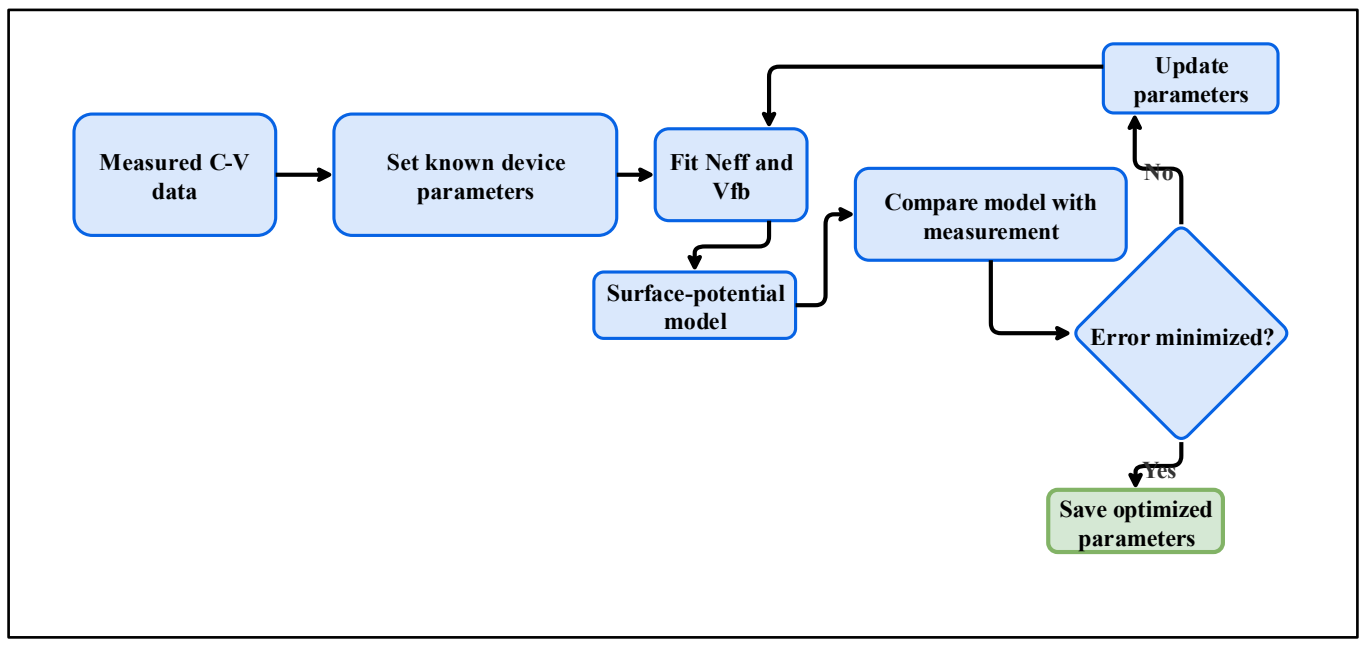

*Figure 7: Along with the interactive GUI tool, an optimizer has been developed to fit and extract MOSCAP geometry, non-idealities, and electrostatic parameters. The figure illustrates the steps involved in the optimization process.*

In addition to manual parameter exploration through the GUI, an automated fitting routine is implemented for parameter extraction from measured C–V data. The optimizer retains the surface-potential model as the forward solver and adjusts only parameters that are identifiable from the selected measurement.

For the demonstrated 1-MHz normalized C–V fit, the measured capacitance is expressed as $(C/C_{\text{max}})$.Because normalization removes the absolute capacitance scale, the device area cannot be extracted from this dataset, and the oxide thickness is supplied independently. The optimizer therefore varies the effective semiconductor doping $(N_{\text{eff}})$ and flatband voltage $(V_{FB})$, with an optional area scale only when absolute capacitance data are available.

Interface-trap kinetics and minority-carrier generation parameters are disabled during the high-frequency single-trace fit because they cannot be uniquely identified from one normalized C–V characteristic. The fitted parameters are obtained by minimizing the difference between measured and simulated capacitance.

The final parameter set is saved in both MATLAB and JSON formats together with the fitting error and model configuration, enabling the optimized state to be reloaded in the interactive environment. For the current test case, the normalized high-frequency fit gives an RMSE of $(0.0211, C/C_{\text{max}})$, corresponding to approximately (2.11%) of the maximum capacitance.

TABLE I.

KEY PARAMETERS

| **Parameter** | ***Descriptions*** | ***Effects on C–V*** |
| --- | --- | --- |
| $\boldsymbol{t_{ox}}, \boldsymbol{C_{ox}}$ | *Gate-oxide thickness/capacitance* | *Sets accumulation capacitance* $C_{OX}$ |
| $\boldsymbol{N}_{\textbf{eff}}$ | Effective well doping | Controls depletion width and minimum capacitance |
| $\boldsymbol{V_{FB}}, \boldsymbol{Q_{ox}}$ | Flatband voltage / effective oxide charge | Horizontal voltage shift |
| $\boldsymbol{D_{it}}, \boldsymbol{\tau_{it}}$ | Effective interface-trap density and response time | Stretch-out and frequency dispersion |
| $\boldsymbol{\tau}_{\textbf{gen}}$ | Effective minority-carrier response time | Inversion recovery / deep-depletion behavior |
| $\boldsymbol{R_s}$ | Series resistance | High-frequency capacitance reduction |
| $\boldsymbol{C_{par}}$ | Fixture/layout parasitic capacitance | Capacitance offset |
| $\boldsymbol{C_{poly}}$ | Poly-depletion capacitance, if applicable | Reduces effective gate capacitance |

# DISCUSSIONS AND FUTURE PLAN

The surface-potential formulation separates the principal mechanisms that can produce similar changes in measured SiC MOSCAP C–V characteristics. Oxide charge primarily shifts the voltage dependence, interface traps modify the transition region and frequency response, limited minority-carrier response affects the depletion-to-inversion behavior, and series resistance can reduce the apparent capacitance at higher frequency. Interactive implementation makes these parameter sensitivities directly observable and helps distinguish physical device behavior from measurement-related effects. The extracted quantities are treated as effective electrical parameters; C–V data alone do not uniquely determine microscopic defect properties or physical generation lifetimes. Additional conductance, transient, or temperature-dependent measurements would be required for such identification. Future work will extend the framework to complex admittance, conductance-based interface-state extraction, transient measurements, and temperature-dependent material parameters. These additions will provide independent constraints on trap and minority-carrier dynamics and support transfer of the extracted gate-stack parameters into SiC CMOS transistor compact models and Process Design Kit Developments.

## Conclusions

A surface-potential-based model was developed for analysis of non-ideal C–V characteristics in 4H-SiC MOS capacitors fabricated within a CMOS process. The formulation combines MOS electrostatics with effective representations of oxide charge, interface-trap response, minority-carrier limitation, and terminal impedance, allowing their influence on the measured response to be examined separately. The same model is implemented in an interactive MATLAB environment for parameter sensitivity analysis and measured-data comparison. The framework provides a physically interpretable basis for SiC MOSCAP characterization and supports subsequent transfer of gate-stack parameters into transistor compact models and SiC CMOS PDK development.

## Acknowledgment

This work was supported in part by the U.S. National Science Foundation under Award No. 2131972, the U.S. Department of Defense through the Army Research Office under Award No. W911NF2520094, and the U.S. Department of Defense through the Army Research Laboratory under Award No. W911NF262A096.

## Refferences